\documentclass[11pt,a4paper]{article}
\usepackage[T1]{fontenc}
\usepackage[utf8]{inputenc}
\usepackage[margin=2.5cm]{geometry}
\usepackage{amsmath,amssymb}
\usepackage{mathpazo}
\usepackage{graphicx}
\usepackage[table]{xcolor}
\usepackage[ruled,vlined]{algorithm2e}
\usepackage{cite}
\usepackage[hyphens]{url}
\usepackage[hidelinks]{hyperref}

\title{Stochastic Geometric-Based Modeling for Partial Offloading Task Computing in Edge-AI Systems}
\author{Hamid Saeedi\thanks{Correspondence: hamid.saeedi@udst.edu.qa} \and Ali Nouruzi}
\date{University of Doha for Science and Technology}

\begin{document}
	\maketitle
	\begin{abstract}
		In this paper, we propose a cooperative model for resource allocation in the context of multi-access edge computing (MEC) under a partial task offloading scenario, while addressing key AI-based system requirements. In particular, we assume that some users can act as edge servers, collaboratively assisting others in conjunction with a central server (CS). The presence of non-i.i.d data in distributed AI systems poses a significant challenge to model accuracy and generalization.	To address these challenges, we formulate an optimization problem aimed at minimizing a loss function that captures both learning model parameters and resource allocation variables. This function is designed to account for the freshness of the data and penalize outdated or irrelevant contributions.	Furthermore, we derive a closed-form upper bound on the expected spatial correlation between users' data tasks. 		This establishes an offloading constraint based on user proximity and data similarity, supporting more informed and efficient decision-making. The problem formulation also includes constraints on the available computational resources at edge servers and the central server, as well as latency requirements imposed on tasks.		Since the joint optimization problem is NP-hard, we develop a practical solution based on projected gradient descent (PGD) method. The results are then compared  against baseline frameworks. The proposed method improves the performance compared to the baseline framework where learning and resource allocation are treated disjointly.  In particular, we show that the proposed method considerably reduces the load on central server and provides considerably less overall delay. Moreover, we equip our solution scheme to also address the non i.i.d. nature of the data \footnote{The source code of paper can be found in \cite{nouruzi2025stochastic}}.
	\end{abstract}
	\noindent\textbf{Keywords:} Resource allocation, Multi-access edge computing, Edge AI, Partial offloading.
	
	\section{INTRODUCTION} \label{intro_section}
	\subsection{State-of-the-Art and Motivations}
	Recent advances in artificial intelligence (AI) have sparked innovation in various technological domains. Most conventional AI solutions rely on centralized computing architectures that depend on large-scale data collection. While these centralized models offer powerful learning, perception, and decision-making capabilities, they have their own limitations in dynamic and uncertain environments.
	Transferring data to a central server and accumulating it for computing is time-consuming and costly.
	Additionally, providing adequate computing resources on a central server is challenging, especially under high demand or time-sensitive conditions.
To address these challenges, researchers have proposed more distributed and adaptive architectures. One prominent approach is multi-access edge computing (MEC), which brings computing and storage resources closer to end devices at the edge of the network. This configuration improves task offloading efficiency and enables real-time system responsiveness. 
\textcolor{black}{Edge AI enables the execution of AI models directly at the network edge, allowing real-time decision-making with reduced latency and lower reliance on centralized servers. This approach is particularly valuable in time-sensitive and resource-constrained environments \cite{ficili2025sensors,bourechak2023confluence}.} Due to the significant advantages of Edge AI, such as enhanced operational efficiency, improved data privacy, and ultra-low latency, global interest and investment in this field have surged in recent years. According to market analysis, the global Edge AI market is projected to exceed 66\$ billion by 2030 \cite{ieee_edge_2030,grandview_edgeai_2030,marketsandmarkets_edgeai_2030}.

Despite its benefits, Edge AI and MEC are faced with several significant challenges. One of the most critical issues is the propagation of uncertainty in distributed environments.
\textcolor{black}{In this regard,
	stochastic geometry models can provide a powerful analytical framework for characterizing spatial randomness and evaluating network performance \cite{10167826,9385418,tran2020stochastic,9378781,zhang2020real}.}
Furthermore, due to asynchronous updates and decentralized model execution, local errors can accumulate and spread across the network, ultimately degrading the overall model accuracy and reliability.
Another major challenge lies in the  non-independent and identically distributed (non-i.i.d) nature of user data. While various solutions have been proposed in the context of federated learning (FL) to mitigate this issue, concerns remain regarding the generalization and reliability of global models trained on highly heterogeneous local datasets \cite{li2020federated}. Such data distribution disparities can significantly disrupt model convergence and performance.
While most existing works on non-i.i.d data in FL and  
\textcolor{black}{machine learning (ML)} focus on non-uniformity of local data distributions (e.g., label skew or quantity skew), fewer studies  address the non-independence aspect, where user data may be statistically correlated or dependent across clients \cite{solans2024non,lu2024federated, jimenez2025thorough}.

%
%
These challenges highlight the need for robust and correlation-aware learning frameworks that maintain accuracy, adaptability, and convergence under decentralized and statistically dependent conditions. In such environments, traditional centralized or federated approaches often fall short, particularly when dealing with heterogeneous and temporally dynamic data \cite{su2022ai,shi2020communication,letaief2021edge}.

To address these limitations, we propose a distributed learning framework tailored for partial task offloading in MEC environments.
Unlike conventional paradigms, our approach enables user devices to selectively offload task-related data to edge or central servers (CS) via data-level cooperation.
This setup leverages local computation, respects delay constraints, and accommodates statistical heterogeneity across users.
A key novelty of our model lies in its integration of spatial and directional task correlations. This is often overlooked in existing works, i.e, the data is treated as being i.i.d which is not an accurate assumption. We introduce a correlation-aware loss function that explicitly incorporates data freshness and penalizes contributions from distant or weakly correlated users. This design enhances the relevance of updates, reduces the impact of outdated or biased data, and improves overall learning robustness in Edge AI systems. Using stochastic geometry analysis, we can analytically guarantee that users can be served by at least one local server at any time.
In summary, the main question addressed in this paper is:  
\textit{
	How can user tasks in a network be served efficiently  under a partial offloading MEC scenario, 
	\textcolor{black}{with priority for edge servers,} while taking into account the characteristics of an AI-driven edge model, including communication latency and the challenges posed by non-i.i.d data?
}
\subsection{Contributions}
Different form previous works 
\cite{hosseinalipour,wang2019adaptive,xiao2022edge,qiao2024asmafl,FANqulaity10013937,FANaccuracy9794317},
this paper introduces a novel cooperative computation framework for partial offloading in MEC environments. The main contributions are as follows:
\begin{itemize}
	\item We propose a cooperative partial offloading model in MEC environments, where tasks can be processed either locally by neighboring users or centrally by a server, taking spatial and directional correlations into account where a closed-form upper bound for spatial correlation is derived to constrain offloading decisions based on user proximity and sensing overlap.
	\\	
	\item To minimize learning loss under delay and resource constraints, a novel optimization problem is formulated that incorporates freshness-aware weighting, correlation modeling, and allocation decisions. Moreover, to improve robustness in non-i.i.d. settings, we integrate Earth Mover’s Distance (EMD) into the loss function to capture distributional dissimilarity among users’ data.
	\\
	\item To ensure scalability, we develop a coordination-free solution method suitable for practical deployment in distributed MEC systems.
	\\
	\item Leveraging stochastic geometry, we provide tractable analytical characterizations of coverage probability and delay distribution, which not only enable probabilistic guarantees on task offloading but also ensure the generalizability of the proposed framework to large-scale and heterogeneous MEC networks.
	\\
	\item We show that using the proposed framework, we can significantly reduce the computation load on the central server compared to baseline schemes and for a given delay threshold, we can give service to considerably higher number of users.
\end{itemize}

\section{RELATED WORKS} \label{related}
In this section, we first review related works on MEC systems and their resource management strategies, followed by a discussion on studies focusing on Edge AI.
Regardless of the method used to solve the optimization problem in MEC-based systems, task offloading is typically classified as either full or partial. In full offloading, the entire task is computed at the edge server, while in partial offloading, the task is split between local and edge computing server to balance latency and resource usage \cite{Khalilimec,Kuang_MEC,Zhang_MEC}.
\textcolor{black}{
	In \cite{malik2022efficient} the authors 
	investigate parallel task offloading in fog-enabled IoT networks, where computational tasks are divided into multiple sub-tasks and executed concurrently across heterogeneous fog nodes. They formulate the resource allocation problem with the objective of minimizing overall task latency while ensuring simultaneous completion of all sub-tasks, which is essential for efficient utilization of distributed resources. To address the inherent instability caused by interdependent task assignments, the authors design a matching-based allocation framework that maintains stable associations between task-originating devices and helper nodes. Through extensive simulations, the proposed method is shown to reduce average latency by up to 52\% under high workload conditions, outperforming several state-of-the-art offloading strategies and demonstrating its suitability for large-scale, delay-sensitive IoT systems
}
In
\cite{xiao2022edge}
the authors propose a computation offloading scheme for IoT  applications involving dependent tasks. This scheme consists of two main components: a multi-queue priority algorithm that schedules dependent sub-tasks, and a deep reinforcement learning method based on Actor-Critic for making dynamic offloading decisions. The framework is designed to minimize task completion time and energy consumption in edge environments by handling task dependencies and fluctuating network conditions efficiently.
By leveraging Lyapunov method, the stochastic optimization problem is stated in
\cite{FANqulaity10013937}
with the aim of providing a joint task offloading and resource allocation framework for edge-assisted machine learning inference. This framework focuses on minimizing end-to-end latency while preserving inference accuracy and queue stability. 
The model considers local and edge inference options, whereby each console can adapt the quality of uploaded data and dynamically decide on offloading and computing strategies. The problem is decomposed into three sub-problems: offloading and channel allocation; data quality adjustment; and computational resource assignment. These sub-problems are solved using convex optimization and low-complexity heuristic methods. Simulation results demonstrate substantial improvements in latency reduction and stability under dynamic edge environments.

In \cite{bolat2025decentralized}, the authors proposed a method called the Decentralized Distributed Sequential Neural Network (DDSNN), tailored for low-power devices in wireless sensor networks, where conventional deep models face strict memory and energy constraints. By sequentially partitioning a LeNet model across multiple nodes, DDSNN enables fully decentralized inference without the need for compression or centralized coordination. In a predictive maintenance case study involving industrial pump vibration data, the framework preserved full precision, achieved 99\% accuracy, and reduced inference latency by nearly 50\% compared to the baseline. Although the accuracy gain over the non-distributed model was marginal, the authors emphasize that in highly resource-constrained  settings, even slight improvements are significant, making DDSNN a practical and scalable solution.

The approach proposed in \cite{qiao2024asmafl} addresses FL in heterogeneous edge environments by allowing each edge device to perform a different number of local updates, adapting to their computational capacity. This idea lays a foundation for handling heterogeneity in edge systems and can be extended further to include other real-world factors. For instance, while the original model focuses on computational diversity, it does not account for communication delays or queuing effects that are common in distributed systems. 
Additionally, the influence of data heterogeneity 
	is not explicitly modeled. 
	
	Authors in 
	\cite{hosseinalipour}
	introduce a dynamic client selection strategy for FL, aiming to improve training efficiency under resource constraints in edge environments. The approach incorporates client-side characteristics such as computation power and data volume into a selection metric to adaptively involve suitable participants in each communication round. This method improves convergence speed and reduces communication cost. However, the model assumes relatively consistent client availability and does not explicitly address delay variability or the impact of severe data heterogeneity, which are common in real-world edge networks. Moreover, the paper focuses primarily on client selection policies rather than modeling deeper aspects such as uncertainty propagation or the effects of delayed or imbalanced updates on global performance. These aspects open opportunities for extending this methodology toward more delay-aware and distribution-sensitive learning frameworks.
	
	To improve personalization in FL, the authors
	in
	\cite{zhao2018federated}
	propose an adversarial training framework combined with data-free knowledge distillation. Their method leverages earth mover’s distance (EMD) to align local and global data distributions, effectively addressing the challenge of non-i.i.d data across clients while preserving privacy. Although this framework improves global model adaptation, it does not consider delay sensitivity, dynamic task partitioning, or computing constraints common in edge environments. Nevertheless, the idea presents a promising direction that can be extended to such realistic, delay-aware, and resource-constrained edge AI settings.
	
	With the aim of addressing label distribution skew in FL, the authors in 
	\cite{9367025}
	propose a novel learning approach that leverages knowledge distillation and a label-invariant teacher-student framework. Their method focuses on mitigating performance degradation due to non-i.i.d label distributions without directly sharing model parameters. This work sheds light on the importance of decoupling label heterogeneity from the model optimization process. While the approach effectively addresses label skew, it can be extended to incorporate delay sensitivity and partial offloading in edge computing environments—dimensions must be considered.
	\\
	\begin{table*}[t]
		\centering
		\caption{Comparison of related works with our proposed framework.}
		\label{table_1}
		\scalebox{.8}{
			\begin{tabular}{|c|c|c|c|}
				\hline
				\rowcolor[HTML]{38FFF8} 
				\textbf{Ref.} & \textbf{Method} & \textbf{Main Contribution} & \textbf{Comparison with Our Work} \\ \hline
				
				\cite{malik2022efficient} & 
				\begin{tabular}[c]{@{}c@{}}Matching-based \\ allocation in fog IoT\end{tabular} & 
				\begin{tabular}[c]{@{}c@{}}Stable parallel sub-task \\ execution, latency reduction\end{tabular} & 
				\begin{tabular}[c]{@{}c@{}}Focuses on fog parallelism, \\ our work integrates spatial \\ correlation and non-i.i.d. \\ modeling in MEC\end{tabular} \\ \hline
				
				\cite{xiao2022edge} & 
				\begin{tabular}[c]{@{}c@{}}Multi-queue scheduling \\ with Actor-Critic DRL\end{tabular} & 
				\begin{tabular}[c]{@{}c@{}}Dependent task completion, \\ energy efficiency\end{tabular} & 
				\begin{tabular}[c]{@{}c@{}}Addresses task dependencies, \\ our work emphasizes correlation- \\ aware offloading and robustness \\ to heterogeneous data\end{tabular} \\ \hline
				
				\cite{FANqulaity10013937} & 
				\begin{tabular}[c]{@{}c@{}}Lyapunov-based \\ stochastic optimization\end{tabular} & 
				\begin{tabular}[c]{@{}c@{}}Joint offloading and resource \\ allocation with latency/queue \\ guarantees\end{tabular} & 
				\begin{tabular}[c]{@{}c@{}}Provides stability analysis, \\ our framework couples delay \\ guarantees with PGD-based \\ optimization\end{tabular} \\ \hline
				
				\cite{bolat2025decentralized} & 
				\begin{tabular}[c]{@{}c@{}}Decentralized Sequential \\ Neural Network (DDSNN)\end{tabular} & 
				\begin{tabular}[c]{@{}c@{}}Lightweight inference \\ across low-power devices\end{tabular} & 
				\begin{tabular}[c]{@{}c@{}}Focuses on TinyML inference; \\ our work targets MEC task \\ offloading with stochastic \\ geometry and learning integration\end{tabular} \\ \hline
				
				\cite{qiao2024asmafl} & 
				\begin{tabular}[c]{@{}c@{}}Adaptive local updates \\ in heterogeneous FL\end{tabular} & 
				\begin{tabular}[c]{@{}c@{}}Handles device heterogeneity \\ by adjusting update counts\end{tabular} & 
				\begin{tabular}[c]{@{}c@{}}Considers computational diversity, \\ our approach also incorporates \\ delay constraints and correlation- \\ aware offloading\end{tabular} \\ \hline
				
				\cite{hosseinalipour} & 
				\begin{tabular}[c]{@{}c@{}}Client selection \\ strategy for FL\end{tabular} & 
				\begin{tabular}[c]{@{}c@{}}Faster convergence, reduced \\ communication overhead\end{tabular} & 
				\begin{tabular}[c]{@{}c@{}}Optimizes participant choice, \\ our framework integrates delay \\ guarantees and data heterogeneity \\ in MEC\end{tabular} \\ \hline
				
				\cite{zhao2018federated} & 
				\begin{tabular}[c]{@{}c@{}}Adversarial FL with \\ Earth Mover’s Distance\end{tabular} & 
				\begin{tabular}[c]{@{}c@{}}Improves global adaptation \\ under non-i.i.d. data\end{tabular} & 
				\begin{tabular}[c]{@{}c@{}}Focuses on privacy-preserving FL, \\ our work extends EMD to MEC \\ with offloading and latency \\ constraints\end{tabular} \\ \hline
				
				\cite{9367025} & 
				\begin{tabular}[c]{@{}c@{}}Label-invariant knowledge \\ distillation in FL\end{tabular} & 
				\begin{tabular}[c]{@{}c@{}}Mitigates label skew \\ via teacher-student framework\end{tabular} & 
				\begin{tabular}[c]{@{}c@{}}Addresses label heterogeneity, \\ our framework also accounts for \\ spatial correlation, partial \\ offloading, and delay guarantees\end{tabular} \\ \hline

				\textbf{Our Work} & 
				\begin{tabular}[c]{@{}c@{}}PGD-based joint \\ optimization in MEC\end{tabular} & 
				\begin{tabular}[c]{@{}c@{}}Cooperative partial offloading, \\ EMD-based robustness to non-i.i.d., \\ stochastic geometry analysis, \\ reduced CS load\end{tabular} & 
				\begin{tabular}[c]{@{}c@{}}Provides unified framework \\ coupling task offloading, \\ correlation modeling, and \\ delay-aware learning optimization\end{tabular} \\ \hline
				
			\end{tabular}
		}
	\end{table*}
	
	\textbf{\textit{
			Symbol Notation:
	}}
	$f_{X}(x)$ and $F_{X}(x)$ denote the probability density function (PDF) and cumulative distribution function (CDF) of $x$. $\Pr(x)$ denotes the probability of $x$. $|.|$ is the absolute value, and $\lceil . \rceil$ is the ceiling function.
	\section{System Model and Parameters} \label{sys_model}
\begin{figure}
		\centering
		\includegraphics[width=.8\linewidth]{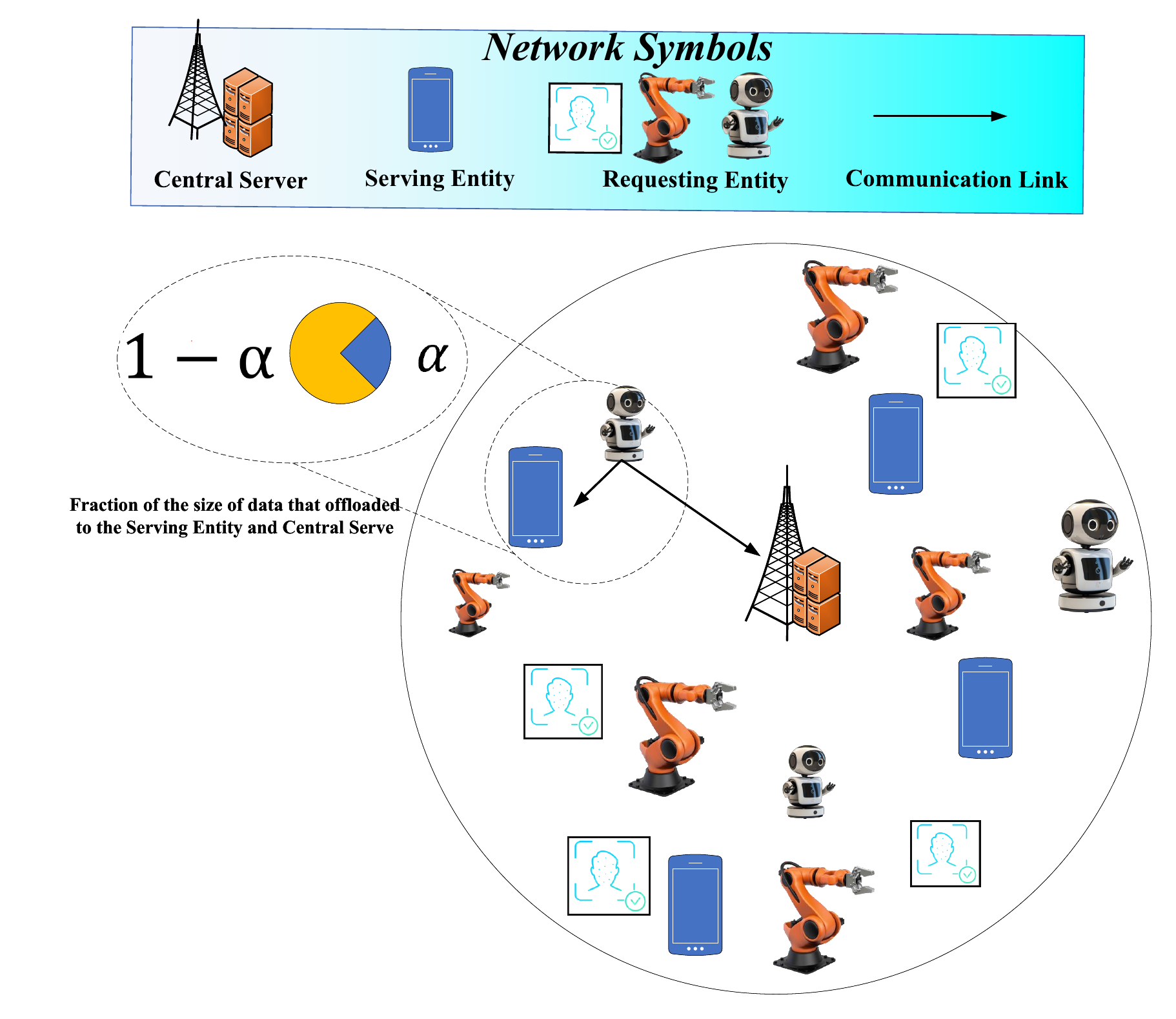}
		\caption{
			A hybrid edge architecture in which some entities request task execution (REs) and others provide computing resources (SEs). A CS is also available for additional offloading. Typical use cases include smart campuses or factories, where IoT devices and robots can be considered as REs, and where attendees smartphones can be considered as SEs performing partial task offloading.
		}
		\label{fig:sys1}
	\end{figure}

	This article focuses on a task offloading scenario in which data-generating equipment, referred to as requesting entities (REs), can delegate their computational tasks either to nearby local edge devices, referred to as serving entity (SEs) or to a centralized server (CS). The goal is to enable efficient and delay-sensitive learning by leveraging Edge AI frameworks, where training occurs across distributed nodes with limited resources and potentially heterogeneous data distributions.
	In this regard, as can be seen in Fig. \ref{fig:sys1}, we consider a central server for task computing.
	
	The set of equipment whose tasks needed to be addressed is represented by
	$\mathcal{RE} = \{r\}^{R}_{1}$. In addition, the set of equipments that can provide  computing resources  for local task computing is denoted by 
	$\mathcal{SE}=\{s\}^{S}_{1}$.
	We assume that the devices are randomly distributed over an area of size $|A|$ (in square meters), following a Poisson Point Process (PPP)~\cite{8976260,9552180,10680341}. 
	Let $\lambda_{\text{SE}}$ and $\lambda_{\text{RE}}$ denote the spatial intensities of  SEs  and  REs, respectively, measured in devices per square meter. 
	According to the properties of the  PPP, the probability of observing exactly \( k \) devices of a given type—either  SEs or RE's within a region of area \( |A| \) is given by
	\textcolor{black}{
		$
		f(k) = \frac{e^{-\lambda |A|} (\lambda |A|)^k}{k!},
		$
	}
	where \( \lambda \in \{\lambda_{\text{SE}}, \lambda_{\text{RE}}\} \) denotes the spatial density (intensity) of SEs or REs, respectively. 
	Furthermore, we assume that the spatial distributions of SEs and RE's are independent of each other, consistent with the properties of independent homogeneous PPPs~\cite{9552180}.
	
	The size of the task for  RE  $r$ is denoted by $D_r$ (in Mbyte), while the computing capacity of    SE  $s$ is represented by $C_s$ (in MBps). Similarly, the computing capacity of the  CS is denoted by $\hat{C}$.
	In this paper, we assume that the task data consists of image-based content.\footnote{For instance, one can envision a scenario involving sensors and mobile robots deployed across environments such as a university campus, smart factory, or smart city. These devices are responsible for capturing images of their surroundings to support perception and decision-making tasks.}
	Accordingly, we adopt a widely used benchmark dataset to model the image data in our experiments.
	In line with this, we define a dynamic field of view (FoV) for each  RE  $r$, represented by an angular direction $\phi^t_r$ at time slot $t$. This direction evolves over time according to:
	$
	\phi^t_r = \phi^0_r + t \varphi,
	$
	where $\phi^0_r \sim [0,2\pi]$ is the initial viewing angle and $\varphi$ is a constant angular increment per time slot. 
	In addition, each RE is assumed to have a symmetric viewing range with a total width of $\tilde{\varphi}$, meaning that at time $t$, RE $r$ can observe all objects located within the angular sector  
	$
	\left[ \phi^t_r - \tfrac{ \tilde{\varphi} }{2}, \, \phi^t_r + \tfrac{ \tilde{\varphi} }{2} \right].
	$
	If the angular displacement $\varphi$ between two consecutive time slots satisfies  
	$\varphi \ge \tilde{\varphi}$,  
	then  the task based on the data collected at time $t$ 
	is assumed to be independent of the task based on the data collected at time $t-1$.  
	Otherwise, a dependency exists, which will be addressed in the subsequent sections.
	
	Furthermore, the maximum visual sensing range for all RE's is assumed to be equal and is represented by $L$.
	In addition, the time that RE 
	$r$
	collects the data for its task, 
	is denoted by
	$
	t-1<
	\tau_r 
	\le
	t
	$.
	Furthermore, the maximum range of each edge server is denoted by $\mathbb{L}$. In this paper, we assume that each RE can be covered by at least $\Bbb {S}$ servers but can only be assigned to one, the details of which is provided in Section \ref{feasibility}.
	\textcolor{black}{
		A data sample from the dataset of RE $r$ is denoted by $x_r \in \mathcal{D}_r$, where $\mathcal{D}_r$ represents the dataset associated with RE $r$.  
		The size of each RE's dataset is modeled as a uniform random variable:
		\begin{align}
			|\mathcal{D}_r| \sim \text{Uniform}[n_{\text{min}}, n_{\text{max}}], \quad \forall r,
		\end{align}
		where $n_{\text{min}}$ and $n_{\text{max}}$ denote the minimum and maximum number of samples, respectively.  
		Here, $n_{\text{max}} = \varrho N$, where $N$ is the total number of samples in the global dataset, and $\varrho \in [0,1]$ quantifies the degree of quantity skew across the REs.
	}
	Due to the transmission over the wireless channel, the received version of this sample at SE $s$ is affected by additive noise and given by
	$
	x_r^s = x_r + n,
	$
	and at the CS, it is received as
	$
	\hat{x}_r = x_r+\hat{n},
	$
	where $n$ and $\hat{n}$ are independent noise terms modeled as Gaussian random variables with distributions $n \sim \mathcal{N}(0, \sigma^2)$ and $\hat{n} \sim \mathcal{N}(0, \hat{\sigma}^2)$, respectively~\cite{Amiri}.
	
	\textcolor{black}{
		We use notation $\delta^{t}_{r,s} \in \{0,1\}$ to represent the assignment variable, where $\delta^{t}_{r,s} = 1$ if RE $r$ is assigned to SE $s$, and $\delta^{t}_{r,s} = 0$ otherwise. 
	}
	Let $\alpha^{t}_r \in [0,1]$ represent the fraction of the data task from RE $r$ that is offloaded to the  CS. Consequently, $(1 - \alpha^{t}_r)$ denotes the \textcolor{black}{fraction} of the task offloaded to the assigned SE $s$.
	Accordingly, the number of data samples offloaded to the CS by RE $r$ is 
	$\lfloor \alpha^{t}_r {D}_r \rfloor$, and we denote this subset as 
	$\hat{\mathcal{D}}_r = \{ \hat{x}_r \}$.
	Similarly, the number of samples offloaded to SE $s$ is 
	$\lfloor (1 - \alpha^{t}_r) {D}_r \rfloor$, and we denote this subset as 
	$\mathcal{D}^{s}_r = \{ x^s_r \}$.
	\section{The Proposed Problem}
	\subsection{Constraints}
	Each RE must be assigned to one SE, as a result,
	\begin{align}
		\sum_s \delta^{t}_{r,s}=1, \forall r, \forall t.
	\end{align}
	Furthermore, the following constraints ensure that the total computational load assigned to each  SE and the CS does not exceed their respective computing capacities:
	\begin{align}
		\label{eq:cap_se}
		&    \sum_{r} \gamma \, \delta^{t}_{r,s} (1 - \alpha^{t}_r) D_r \le C_s, \quad \forall s,  \forall t,
		\\
		\label{eq:cap_cs}
		&    \sum_{r} \gamma \, \alpha^{t}_r D_r \le \hat{C}, \forall t,
	\end{align}
	where $\gamma$ is a scaling coefficient that quantifies the computational cost per bit of data~\cite{savi2019impact}.
	In addition, we consider computing delay, transmission delay, and queuing delay.
	The computing delay is calculated by:
	{\small
		\begin{align}
			\label{delay_comp}
			T_{r,\text{Comp}} = \frac{\alpha^{t}_{r}D_r}{\hat{C}} +\frac{(1-\alpha^{t}_r)D_r}{C_s}, \forall r.
		\end{align}
	}The transmission delay also is obtained by:
	{\small
		\begin{align}
			\label{delay_trans}
			T_{r,\text{Trans}} =  \frac{\alpha^{t}_{r}D_r}{\hat{V}} + \frac{(1-\alpha^{t}_{r}D_r)}{V}, \forall r,
		\end{align}
	}where $V$ and $\hat{V}$ are the transmission data rate between RUs and SUs and the CS, in Mbyte per second,  respectively.
	By considering the $M/G/1$ queuing model for both the  CS and the SEs, the total queuing delay experienced by RE $r$ under partial offloading is expressed as follows~\cite{paymard2022resource}:
	\begin{align}
		T_{r,\text{Que}} = 
		\alpha^{t}_r \cdot \frac{\Gamma_{\text{CS}} (\frac{1}{\mu_{\text{CS}}})^2}{2(1 - \rho_{\text{CS}})} 
		+
		(1 - \alpha^{t}_r) \cdot \frac{\Gamma_s (\frac{1}{\mu_{\text{s}}})^2}{2(1 - \rho_s)},
	\end{align}
	where
	$ {\Gamma}_{\text{CS}} = |A|\lambda_{\text{RE}} ,$ and $ {\Gamma}_s =\sum_r \delta^s_r$ denote the arrival rates of tasks at the CS and SEs, respectively.
	$\mu_{\text{CS}}= \frac{\hat{C}}{\gamma B_r}$ and $\mu_s= \frac{C_s}{\gamma B_r}$ are the service rates of the CS and SEs.
	$\rho_{\text{CS}} =  {\Gamma}_{\text{CS}} / \mu_{\text{CS}}$ and $\rho_s =  {\Gamma}_s/ \mu_s$ are the server utilization factors and must be less than 1 to ensure system stability.
	Finally, by the following constraint, we guarantee that total delay 
	$T_{\text{Max}}$
	must be less than threshold of maximum delay $T_{\text{Max}}$:
	\begin{align}
		T_{r,\text{Comp}}+T_{r,\text{Trans}}+T_{r,\text{Que}}= T_{r,\text{Total}}\le T_{\text{Max}}, \forall r.
	\end{align}
	\subsection{Data Freshness and Distribution-Aware Loss Modeling}
\begin{figure}
		\centering
		\includegraphics[width=1\linewidth]{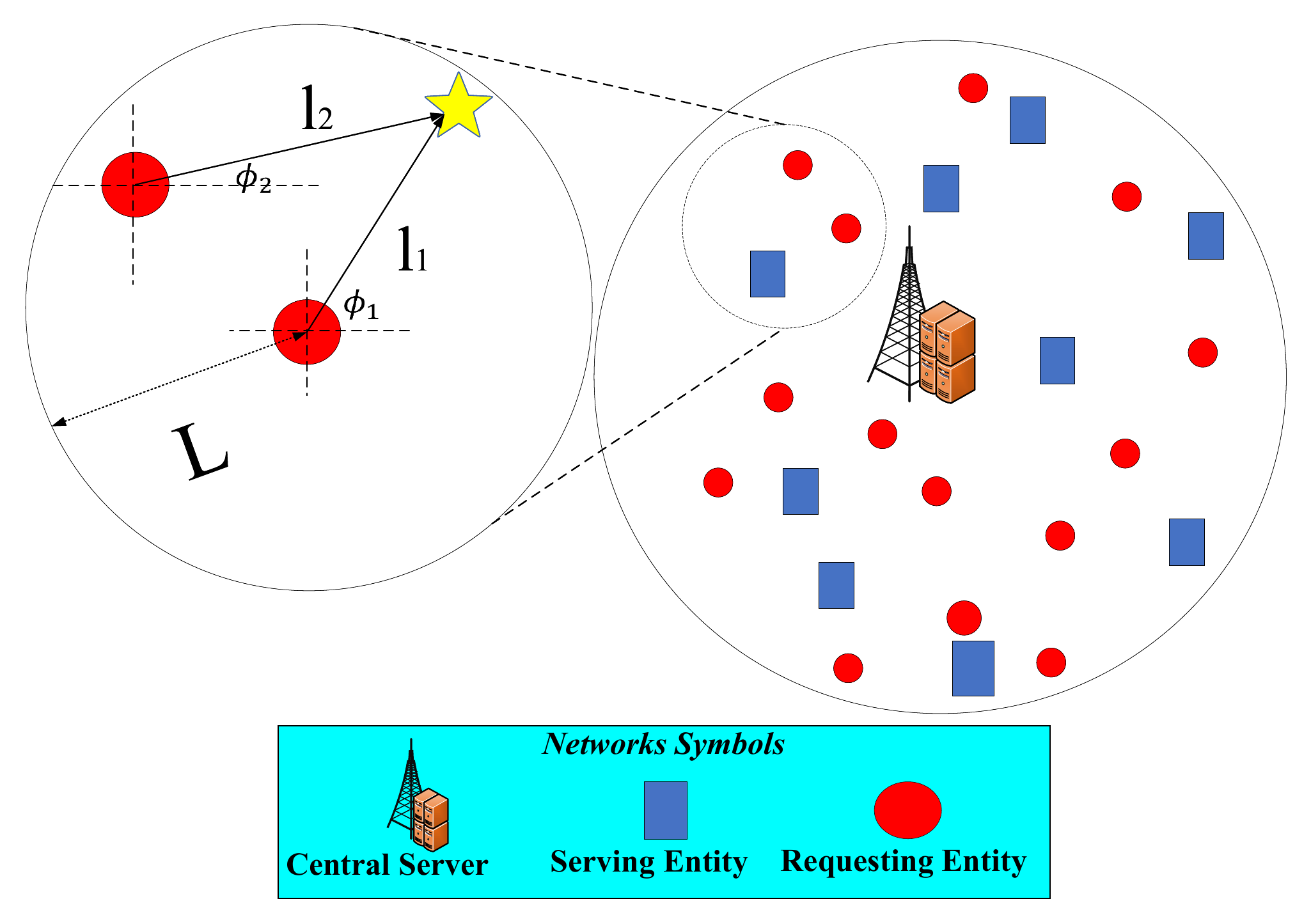}
		\caption{An illustrative example of how the FoV  of RE's overlap and how their spatial correlation influences their observations.
		}
		\label{fig:angle_space}
	\end{figure}

	Due to the geographical distribution of REs, each RE observes a distinct data distribution, leading to statistical heterogeneity (non-i.i.d) across the system.
	This diversity may adversely affect model convergence, as many solutions assume i.i.d data and are developed based on this assumption. We refer to this scenario as \emph{non-i.i.d blind} and we try to develop a \emph{non-i.i.d. aware} model. 
	To do so, we formulate a delay-aware and distribution-sensitive loss model that incorporates statistical dissimilarity, temporal dynamics, and communication delay penalties. The global loss function at the CS  is given by:
	\begin{align}
		L(\alpha,\theta) = \sum_{r} \sum_{\hat{x}_r \in \hat{\mathcal{D}}_r}
		\frac{\alpha^{t}_r D_r}{\sum_{r} \alpha^{t}_r D_r} 
		\, l(\hat{x}_r ; \theta) {\nu}(\tau_{r}), \forall t, 
	\end{align}
	where $l(x_r; \theta)$ is the local loss.
	In parallel, the loss function at each SE $s$ is computed as:
	{\small
		\begin{align}
			&L_{s}(\alpha,\delta,\theta_s) =
			\\
			\nonumber
			&\sum_{r} 
			\sum_{x^s_r \in \mathcal{D}^{s}_r}
			\frac{\delta^{t}_{r,s}((1-\alpha^{t}_r)D_r)}{
				\sum_{r}\delta^{t}_{r,s}((1-\alpha^{t}_r)D_r)}  l(x^s_r;\theta_s) {g_r^{(t)}}  {\nu}(\tau_{r}), \quad \forall s,
		\end{align}
	}
	\\where the delay penalty term is defined as
	$
	\nu(\tau_r) = e^{-(t - \tau_r)},
	$
	and $\tau_r$ denotes the time when the sample from RE $r$ was generated. This function prioritizes fresher data by assigning smaller penalties to more recent samples.
	The dissimilarity coefficient $g_r^{(t)}$ quantifies the statistical distance between RE $r$’s local distribution and the global distribution using  EMD:
	\begin{align}
		\label{g_rt}
		g_r^{(t)} = \exp({-\sum_{k=1}^{K} \left|\hat{\mathcal{P}}_{r,k}^{(t)} - \mathcal{P}_{k}^{(t)} \right|w_k}), \forall r.
	\end{align}
	To model temporal dynamics, assuming that at time slot $t-1$, only $K' $ classes have been observed (i.e., ${\mathcal{P}}^{(t-1)}_{r,k} > 0$), while the remaining $K - K'$ classes are unseen, the estimated class probabilities at time $t$ are:
	\begin{align}
		\label{quantity_skew}
		\hat{\mathcal{P}}_{r,k}^{(t)} \approx 
		\begin{cases}
			\mathcal{P}_{r,k}^{(t-1)} \cdot e^{\kappa_{\text{time}}\max(-1,K'-K)}, & \text{if } \mathcal{P}_{r,k}^{(t-1)} > 0, \\
			\epsilon, & \text{if } \mathcal{P}_{r,k}^{(t-1)} = 0,
		\end{cases}
	\end{align}
	where $\kappa_{\text{time}}$ controls the decay of outdated distributions and $\epsilon$ ensures normalization (as shown in \textcolor{black}{Appendix}~\hyperref[App1]{I}).
	Furthermore, if all classes have been seen at time slot 
	$t-1$, $(\mathcal{P}_{r,k}^{(t-1)}>0, \forall k)$, we assume that  $\hat{\mathcal{P}}_{r,k}^{(t)} \
	\approx
	\mathcal{P}_{r,k}^{(t-1)}, \forall r, \forall k$.
	\\
	In addition, each RE is assumed to have a symmetric FoV  with total angular width $\tilde{\varphi}$, centered around its viewing angle $\phi_r$. That is, at time $t$, RE $r$ can observe all objects located within an angular sector of width $\tilde{\varphi}$ centered at $\phi_r$.
	We further incorporate both spatial and directional correlations between the tasks of RE's $r$ and $r'$. These correlations are determined by their relative position vectors $\boldsymbol{l}_r$ and 
	$\boldsymbol{l}_{r'}$
	where we have
	\begin{align}
		(\|\boldsymbol{l}_{r}\|\sim
		\text{Uniform}[0,L], \forall r),
	\end{align}
	and their respective viewing angles $\phi_r$ and $\phi_{r'}$. The directional similarity is captured by the angular difference $\Delta\phi = |\phi_r - \phi_{r'}|$.
	In Fig.~\ref{fig:angle_space}, we illustrate an example of spatial correlation between the  FoVs of RE~1 and RE~2 for observing a point located at positions $\boldsymbol{l}_1$ and $\boldsymbol{l}_2$, with angle $\phi_1$ and $\phi_2$, respectively.
	Accordingly, the task correlation between RE $r$ and RE $r'$ is  modeled as
	{\small
		\begin{align}
			\mathcal{C}_{r,r'} \;=\;
			\begin{cases}
				\displaystyle 
				\exp\!\left(
				-\dfrac{
					\|\boldsymbol{l}_{r}\|^{2} + \|\boldsymbol{l}_{r'}\|^{2} 
					- 2\,\|\boldsymbol{l}_{r}\|\,\|\boldsymbol{l}_{r'}\|\,\cos(\Delta\phi)
				}{2L}
				\right),
				\\
				\quad\quad\quad\quad\quad\quad\quad \text{if }\; 0 \le \|\boldsymbol{l}_{r}\|,\|\boldsymbol{l}_{r'}\| \le L,\;\; 0 \le \Delta\phi \le \tilde{\varphi}, 
				\\
				\\[.1ex]
				0,\quad\quad\quad\quad\quad\quad\quad\quad\text{otherwise.}
			\end{cases}
		\end{align}
	}
	Hereupon, with the aim of quantifying the average task correlation between two randomly located REs, the expected correlation must satisfy the following inequality:
	{\small
		\begin{align}
			&\mathbb{E}[\mathcal{C}_{r,r'}] \le \kappa
			\\
			\nonumber
			&= \frac{1}{L^2 \tilde{\varphi}} 
			\int_{0}^{\tilde{\varphi}} 
			\int_{0}^{L} 
			\int_{0}^{L} 
			\mathcal{C}_{r,r'}
			\, dl_1\, dl_2\, d\Delta\phi 
			\le \kappa.
		\end{align}
	}
	To simplify the analysis, we approximate the average correlation between two RE's as a function of their angular difference $\Delta\phi$. Assuming both RE's are located at their expected distances from a reference point ($\mathbb{E}[l] = L/2$), the correlation simplifies to:
	\begin{align}
		\mathcal{C}(\Delta\phi) \approx \exp\left(-\frac{L}{2} (1 - \cos(\Delta\phi)) \right).
	\end{align}
	Given a correlation threshold $\kappa$, the maximum allowable angular deviation $\Delta\phi^*$ is obtained by:
	\begin{align}
		\Delta\phi \le \Delta\phi^* = \arccos\left(1 + \frac{2}{L} \ln \kappa \right).
	\end{align}
	To ensure that the task correlation between any two RE's remains below a desired threshold $\kappa$ even under worst-case spatial alignment, the FoV parameter $\tilde{\varphi}$ must satisfy:
	\begin{align}
		\label{treshold_kappa}
		\arccos\left(1 + \frac{2}{L} \ln \kappa \right)  \le\tilde{\varphi},
	\end{align}
	provided that the argument of the $\arccos$ function lies within $[-1, 1]$. This condition offers a practical design guideline to ensure sufficient angular separation for correlation suppression.
	\subsection{Problem Formulation}
	With the aim of minimizing the total loss of the system, i.e., the loss of the CS and SEs over variables $\boldsymbol{\alpha}$,  $\boldsymbol{\delta}$, and  $\boldsymbol{\theta}$, subject to constraints discussed above, we state the following optimization problem:
	
	\begin{subequations}
		\label{problem}
		\begin{align}
			\min_{\boldsymbol{\alpha,\delta,\theta}} \quad 
			&
			L_{\text{CS}}(\boldsymbol{\alpha,\theta}) +
			\sum_{s} 
			L_{s}(\boldsymbol{\alpha,\delta,\theta}) ,
			\\
			\label{c1}
			\text{s.t:}\quad
			& \sum_s \delta^{t}_{r,s} = 1, \forall r, \forall t,
			\\
			\label{c2}
			&T_{r,\text{Total}}\le T_{\text{Max}}, \forall r,
			\\
			\label{c3}
			&    \sum_{r} \gamma \, \delta^{t}_{r,s} (1 - \alpha^{t}_r) B_r \le C_s, \quad \forall s, 
			\\
			\label{c4}
			&    \sum_{r} \gamma \, \alpha^{t}_r B_r \le \hat{C},
		\end{align}
	\end{subequations}
	where constraint~\eqref{c1} ensures that each RE is assigned to exactly one SE.  
	In \eqref{c2}, we ensure that the total delay remains below the maximum allowable threshold $T_{\text{Max}}$.  
	Furthermore, constraints~\eqref{c3} and~\eqref{c4} ensure that the sizes of the tasks offloaded to the local SEs and the CS do not exceed their respective computing capacities.
	\section{Feasibility Analysis} \label{feasibility}
	In this section, we present a mathematical analysis to evaluate the feasibility of the system and ensure its consistency.
	\textcolor{black}{
		Based on the properties of a homogeneous PPP, the PDF of the distance $D$ between a  RE and its nearest serving entity (SE) is given by  
		\begin{equation}
			f_D(d) = 2 \pi \lambda_{\text{SE}} d \, e^{-\lambda_{\text{SE}} \pi d^2}, \quad d \geq 0,
		\end{equation}
		where $\lambda_{\text{SE}}$ denotes the density of SEs.  
		The expected distance can be derived as
		\begin{equation}
			\mathbb{E}[D] = \frac{1}{2\sqrt{\lambda_{\text{SE}}}}.
		\end{equation}
		To guarantee that RE's are within a maximum distance threshold $d_{\max}$ from at least one SE with high probability, we impose
		\begin{equation}
			\Pr(D \leq d_{\max}) = 1 - e^{-\lambda_{\text{SE}} \pi d_{\max}^2} \geq 1 - \varepsilon,
		\end{equation}
		where $\varepsilon$ is the outage tolerance (i.e., the probability that an RE is not covered within $d_{\max}$).  
		Rearranging the above condition yields the following requirement on the SE density:
		\begin{equation}
			\lambda_{\text{SE}} \geq \frac{-\ln(\varepsilon)}{\pi d_{\max}^2}.
		\end{equation}
		This condition provides a lower bound on the spatial density of SEs to achieve a coverage probability of at least $1-\varepsilon$ within the distance threshold $d_{\max}$.}
	To satisfy the requirement that each RE is covered by at least $\mathbb{S}$ servers, we analyze the coverage under a homogeneous PPP. Let $\tilde{\mathbb{S}}$ denote the number of SEs within distance $\mathbb{L}$ of a typical RE. Then, $\tilde{\mathbb{S}} \sim \text{Poisson}(\lambda_{\text{SE}} \pi \mathbb{L}^2)$. To ensure $\mathbb{P}(N \ge \mathbb{S}) \ge 1 - \tilde{\varepsilon}$, we must have:
	\begin{equation}
		\sum_{k=0}^{\mathbb{S}-1} \frac{(\lambda_{\text{SE}} \pi \mathbb{L}^2)^k}{k!} e^{-\lambda_{\text{SE}} \pi \mathbb{L}^2} \le \tilde{\varepsilon},
	\end{equation}
	which implicitly yields a lower bound on $\lambda_{\text{SE}}$ as a function of $\mathbb{L}$ and the target reliability $1-\tilde{\varepsilon}$.
	For example, to ensure that each RE is covered by at least $\mathbb{S} = 3$ servers with probability at least $0.95, (\tilde{\varepsilon}=0.05)$, the required coverage intensity is  approximately equal to $6.30$. Thus, the minimum server density must satisfy $\lambda_{\text{SE}} \ge \frac{6.30}{\pi \mathbb{L}^2}.
	$
	For $\mathbb{L} = 100$ meters, this yields $\lambda_{\text{SE}} \ge 2.01 \times 10^{-4} \, \text{servers/m}^2$.
	\textcolor{black}{
		Hereupon the set of servers to which  RE $r$ can be assigned based on the physical distance, is denoted by 
		$\mathfrak{S}_r$.
	}
	Assuming identical task sizes \(D_r = \bar{D}\) and SE capacities \(C_s = \bar{C}\), the total required computing resources in the network is \(RE \bar{D}  \gamma\). If all RE's adopt a uniform offloading strategy \(\alpha^{t}_r = \bar{\alpha}\), then the computing loads are split as \(\bar{D} \gamma \bar{\alpha} RE\) for the CS and \(\bar{D} \gamma (1 - \bar{\alpha}) RE\) for the SEs.
	Assuming the total CS capacity is \(\hat{C}\) and the total SE capacity is \(\lambda_{\text{SE}} |A| \bar{C}\), the maximum number of RE's the network can support under this strategy is
	$
	RE_{\text{Max}}(\bar{\alpha}) = \min\left\lfloor \frac{\hat{C}}{\bar{D} \gamma \bar{\alpha}},\ \frac{\lambda_{\text{SE}} |A| \bar{C}}{\bar{D} \gamma (1 - \bar{\alpha})} \right\rfloor.
	$
	
\begin{figure}
		\centering
		\includegraphics[width=.8\linewidth]{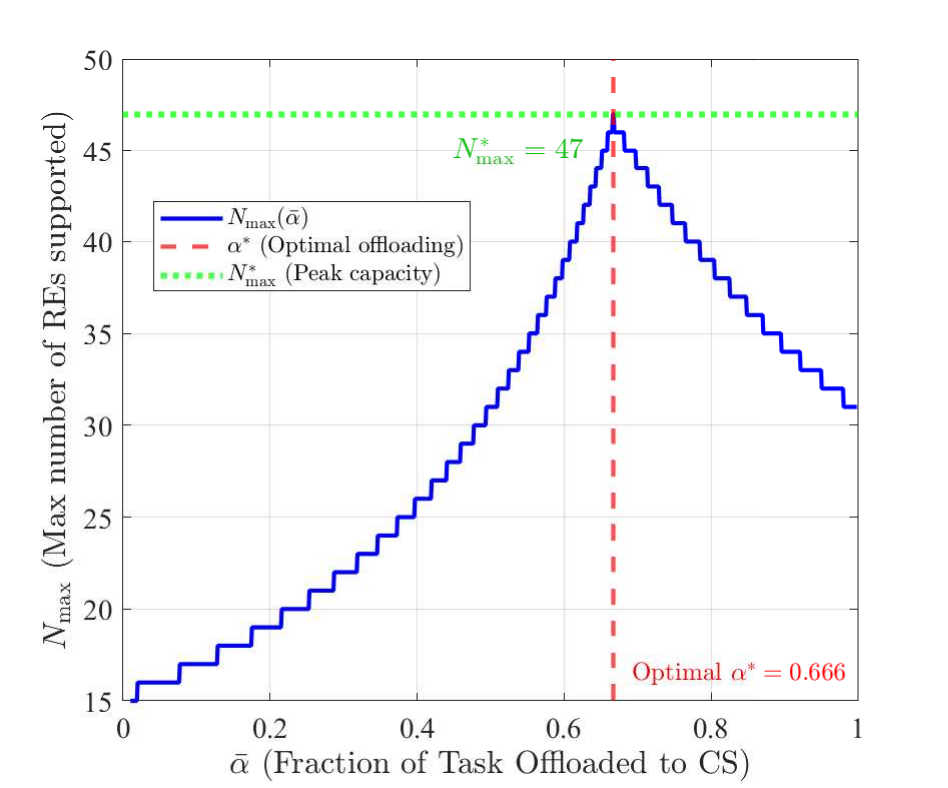}
		\caption{Effect of $\bar{\alpha}$ on the maximum number of RE's supported by the network.}
		\label{fig:opt-alpha}
	\end{figure}

	While this analysis offers an upper bound, it \textcolor{black}{lacks} the binary task assignment variables \(\delta_r^s\), which determines the actual RE-to-SE assignments. Therefore, this result is idealized, and the practical feasibility depends on whether local SE constraints are satisfied under the discrete allocation structure.
	The value of $\bar{\alpha}$ that maximizes RE support can be obtained analytically as
	$
	\bar{\alpha}^* = \frac{\hat{C}}{\lambda_{\text{SE}} |A| \bar{C} + \hat{C}}.
	$
	Fig. \ref{fig:opt-alpha} illustrates this trade-off across values of \(\bar{\alpha}\).
	\section{Solution Method} \label{solution}
	\subsection{Dataset Description}
	To evaluate the performance of the proposed model, we use the widely adopted \textit{MNIST} dataset in image classification and \textcolor{black}{ML-based systems}
	~\cite{mu2022federated,wang2020optimizing,he2020group}.  
	The MNIST dataset consists of 70{,}000 gray-scale images of handwritten digits (0--9), each of size $28 \times 28$ pixels, with 60{,}000 samples for training and 10{,}000 for testing~\cite{deng2012mnist,mnist_pwcode}. 
	To simulate a realistic \textcolor{black}{ML} based setting, both datasets are partitioned in a non-i.i.d fashion across multiple edge nodes. Each node is assigned a unique subset of the data to reflect user-specific distributions, capturing the impact of data heterogeneity and decentralized learning on model performance.
	\subsection{Proposed Solution}
	We address the joint optimization problem in~\eqref{problem}, which involves the offloading ratios $\boldsymbol{\alpha}$, task assignment variables $\boldsymbol{\delta}$, and learning model parameters $\boldsymbol{\theta}$. 
	The combinatorial nature of the binary assignment variables makes direct optimization computationally prohibitive. 
	To overcome this challenge, we employ a continuous relaxation framework, in which discrete decision variables are parameterized through smooth mappings and optimized via projected gradient descent (PGD).
	
	\paragraph{Assignment Relaxation.}
	Let $d_{r,s}$ denote the distance between  RE  $r$ and serving entity (SE) $s$. 
	The normalized distance is defined as
	\begin{align}
		\bar{d}_{r,s} \triangleq \frac{d_{r,s}}{d_{\max}}, 
		\qquad d_{\max} = \max_{r,s} d_{r,s}.
	\end{align}
	The normalized load of SE $s$ at time $t$ is
	\begin{align}
		\tilde{C}^{\,t}_s = 
		\frac{\sum\limits_{r} \tilde{\delta}^{t}_{r,s}\,(1-\alpha^{t}_r)D_r}{C_s},
		\qquad
		h_s^{\,t} \triangleq [1-\tilde{C}^{\,t}_s]_+,
	\end{align}
	where $h_s^t$ represents the fraction of available capacity at SE $s$, and $[x]_+ \!=\! \max\{0,x\}$. 
	Based on these features, we define an affinity score between RE $r$ and SE $s$:
	\begin{align}
		q^{\,t}_{r,s} = 
		\exp\!\big(-\lambda_d \bar d_{r,s}\big)\,
		\exp\!\big(-\lambda_\ell \tilde C^{\,t}_s\big),
		\quad \lambda_d,\lambda_\ell > 0,
	\end{align}
	which encourages assignments toward nearby and less-loaded servers. 
	matrix,$
	\boldsymbol{b}^t \triangleq \{b^t_{r,s}\}_{r,s},
	$
	are then expressed as a linear parametric function:
	\begin{align}
		b^{t}_{r,s} = \beta_0 
		+ \beta_d (1-\bar d_{r,s})
		+ \beta_\ell h_s^{\,t}
		+ \beta_q \log q^{\,t}_{r,s}.
	\end{align}
	The relaxed assignment is obtained via a softmax mapping:
	\begin{align}
		\tilde{\delta}^{t}_{r,s} = 
		\frac{\exp(b^{t}_{r,s})}{\sum_{s'}\exp(b^{t}_{r,s'})},
	\end{align}
	which ensures $\tilde{\delta}^t_r$ lies on the probability simplex.
	
	\paragraph{Offloading Ratio Relaxation}
	For each RE $r$, we define an aggregate edge suitability score:
	\begin{align}
		G_r^{\,t} \triangleq \sum_{s} \tilde{\delta}^{t}_{r,s}\,h_s^{\,t},
	\end{align}
	which increases when nearby SEs have higher available capacity. 
	The central-server logit, collected into the vector 
	$
	\boldsymbol{a}^t \triangleq \{a^t_r\}_r,
	$
	is parameterized as
	\begin{align}
		a_r^{\,t} = \tau_0 - \tau_1 G_r^{\,t}, \qquad \tau_1 > 0,
	\end{align}
	leading to the relaxed offloading ratio
	\begin{align}
		\alpha_r^{\,t} = \sigma(a_r^{\,t}),
	\end{align}
	where $\sigma(\cdot)$ is the sigmoid function. 
	Thus, higher edge suitability $G_r^t$ reduces $\alpha_r^t$, prioritizing task processing at the edge.
	
	\paragraph{Joint Optimization}
	The relaxed decision variables $(\boldsymbol{a},\boldsymbol{b})$ and the learning model parameters $\boldsymbol{\theta}$ are optimized on the augmented objective:
	\begin{align}
		\mathcal{L}_{\text{total}} = \mathcal{L}_{\text{Task}} 
		+ \lambda_{1}\,\mathfrak{P}_{\text{capacity}}
		+ \lambda_{2}\,\mathfrak{P}_{\text{delay}}.
	\end{align}
	Here, $\mathcal{L}_{\text{Task}}$ denotes the unsupervised learning loss, composed of a reconstruction term and a distribution-alignment term to address non-i.i.d. data across servers:
	\begin{align}
		\mathcal{L}_{\text{Task}} 
		= \mathbb{E}\!\big[\|x-\hat{x}(z)\|^2\big] 
		+ \mu \,\mathcal{D}\!\left(p(z|\text{edge}),\, p(z|\text{CS})\right),
	\end{align}
	where $\hat{x}(z)$ denotes the reconstructed task from latent representation $z$, and $\mathcal{D}$ is a statistical divergence measure. 
	The penalty terms ensure feasibility with respect to capacity and delay constraints:
	\begin{align}
		&\mathfrak{P}_{\text{capacity}} = \mathbb{E}\!\left[\max\{0,\; U(\theta)-C_{\max}\}\right], 
		\\
		&\mathfrak{P}_{\text{delay}} = \mathbb{E}\!\left[\max\{0,\; T(\theta)-T_{\max}\}\right].
	\end{align}
	
	\paragraph{Projected Gradient Descent (PGD)}
	The optimization problem in~\eqref{problem} is of the constrained form
	\begin{align}
		\min_{\mathbf{x} \in \mathcal{C}} f(\mathbf{x}), 
		\qquad 
		\mathbf{x} \triangleq (\boldsymbol{\alpha}, \boldsymbol{\delta}, \boldsymbol{\theta}),
	\end{align}
	where $f(\mathbf{x})$ is the total system loss and $\mathcal{C}$ is the feasible set induced by~\eqref{c1}--\eqref{c4}. 
	To solve this, PGD alternates between a gradient step
	\begin{align}
		\mathbf{y}^{(k+1)} &= \mathbf{x}^{(k)} - \eta \nabla f(\mathbf{x}^{(k)}),
	\end{align}
	and a projection step
	\begin{align}
		\mathbf{x}^{(k+1)} &= \Pi_{\mathcal{C}} \big( \mathbf{y}^{(k+1)} \big),
	\end{align}
	where $\eta > 0$ is the learning rate and $\Pi_{\mathcal{C}}(\cdot)$ denotes Euclidean projection onto $\mathcal{C}$:
	\begin{align}
		\Pi_{\mathcal{C}}(\mathbf{y}) = \arg\min_{\mathbf{z} \in \mathcal{C}} \|\mathbf{z}-\mathbf{y}\|_2.
	\end{align}
	The gradient step reduces the objective in the unconstrained space, while the projection enforces feasibility with respect to capacity and delay. 
	Under mild assumptions (e.g., Lipschitz continuity of $\nabla f$), PGD converges to a first-order stationary point.
	\paragraph{PGD Updates}
	At each iteration $k$, the relaxed logits $(\boldsymbol{a},\boldsymbol{b})$ and the model parameters $\boldsymbol{\theta}$ are updated via
	\begin{align}
		\boldsymbol{a}^{(k+1)} &= \boldsymbol{a}^{(k)} - \eta_a \nabla_{\boldsymbol{a}} \mathcal{L}_{\text{total}}^{(k)}, \\
		\boldsymbol{b}^{(k+1)} &= \boldsymbol{b}^{(k)} - \eta_b \nabla_{\boldsymbol{b}} \mathcal{L}_{\text{total}}^{(k)}, \\
		\boldsymbol{\theta}^{(k+1)} &= \boldsymbol{\theta}^{(k)} - \eta_\theta \nabla_{\boldsymbol{\theta}} \mathcal{L}_{\text{total}}^{(k)}.
	\end{align}
	The sigmoid and softmax mappings ensure that $\boldsymbol{\alpha}$ and $\boldsymbol{\delta}$ remain valid throughout the updates. 
	Finally, discrete assignments are obtained as
	\begin{align}
		\delta^{t}_{r,s} = \mathbf{1}\left[s = \arg\max_{s'} \tilde{\delta}^{t}_{r,s'}\right].
	\end{align}
	The overall procedure is summarized in Algorithm~\ref{Alg_join}.
	\begin{algorithm}[t]
		\renewcommand{\arraystretch}{0.8}
		\caption{Joint PGD-based Offloading and Assignment Optimization}
		\label{Alg_join}
		\textbf{Hyper-parameters:} Server capacities $\{C_s\}$, maximum delay $T_{\max}$, learning rates $\eta_a, \eta_b, \eta_\theta$, penalty weights $\lambda$, initial logits $\boldsymbol{a}^0, \boldsymbol{b}^0$, initial model parameters $\boldsymbol{\theta}^0$. \\
		
		\For{each time slot $t$}{
			\For{iteration $k$}{
				\textbf{Compute offloading ratios:}
				\[
				\alpha^{t,k}_r = \sigma\big(a_r^{(k)}\big), \quad \forall r
				\]
				
				{Compute soft assignments:}
				\[
				\tilde{\delta}_{r,s}^{(k)} = \frac{\exp\big(b_{r,s}^{(k)}\big)}{\sum_{s'} \exp\big(b_{r,s'}^{(k)}\big)}, \quad \forall r,s
				\]
				
				{Evaluate total loss (including penalties):}
				\[
				\mathcal{L}^{(k)} = \mathcal{L}\big(\alpha^{(k)}, \tilde{\delta}^{(k)}, \theta^{(k)}\big)
				\]
				
				{Compute gradients:}
				\[
				g_a = \nabla_{\boldsymbol{a}} \mathcal{L}^{(k)}, \quad
				g_b = \nabla_{\boldsymbol{b}} \mathcal{L}^{(k)}, \quad
				g_\theta = \nabla_{\theta} \mathcal{L}^{(k)}
				\]
				
				{Update parameters:}
				\\
				$
				a^{(k+1)} = a^{(k)} - \eta_a g_a,\quad
				$
				
				$
				b^{(k+1)} = b^{(k)} - \eta_b g_b,\quad
				$
				
				$
				\theta^{(k+1)} = \theta^{(k)} - \eta_\theta g_\theta
				$
			}
		}
	\end{algorithm}
	\paragraph{Implementation}
	The entire framework is implemented in PyTorch. Both the unsupervised reconstruction/alignment objective and the penalty terms are differentiable tensors. Using \texttt{autograd}, gradients are propagated through all components, enabling end-to-end training of $(\boldsymbol{\alpha},\boldsymbol{\delta},\boldsymbol{\theta})$ via stochastic PGD updates.
	\section{Performance Evaluation}
	In this part, we evaluate the performance of the proposed MEC-based Edge AI framework under different system configurations, focusing on the interplay between task offloading, computation capacity, and data heterogeneity.
	\subsection{Task Offloading and Delay}
\begin{figure}
		\centering
		\includegraphics[width=1.05\linewidth]{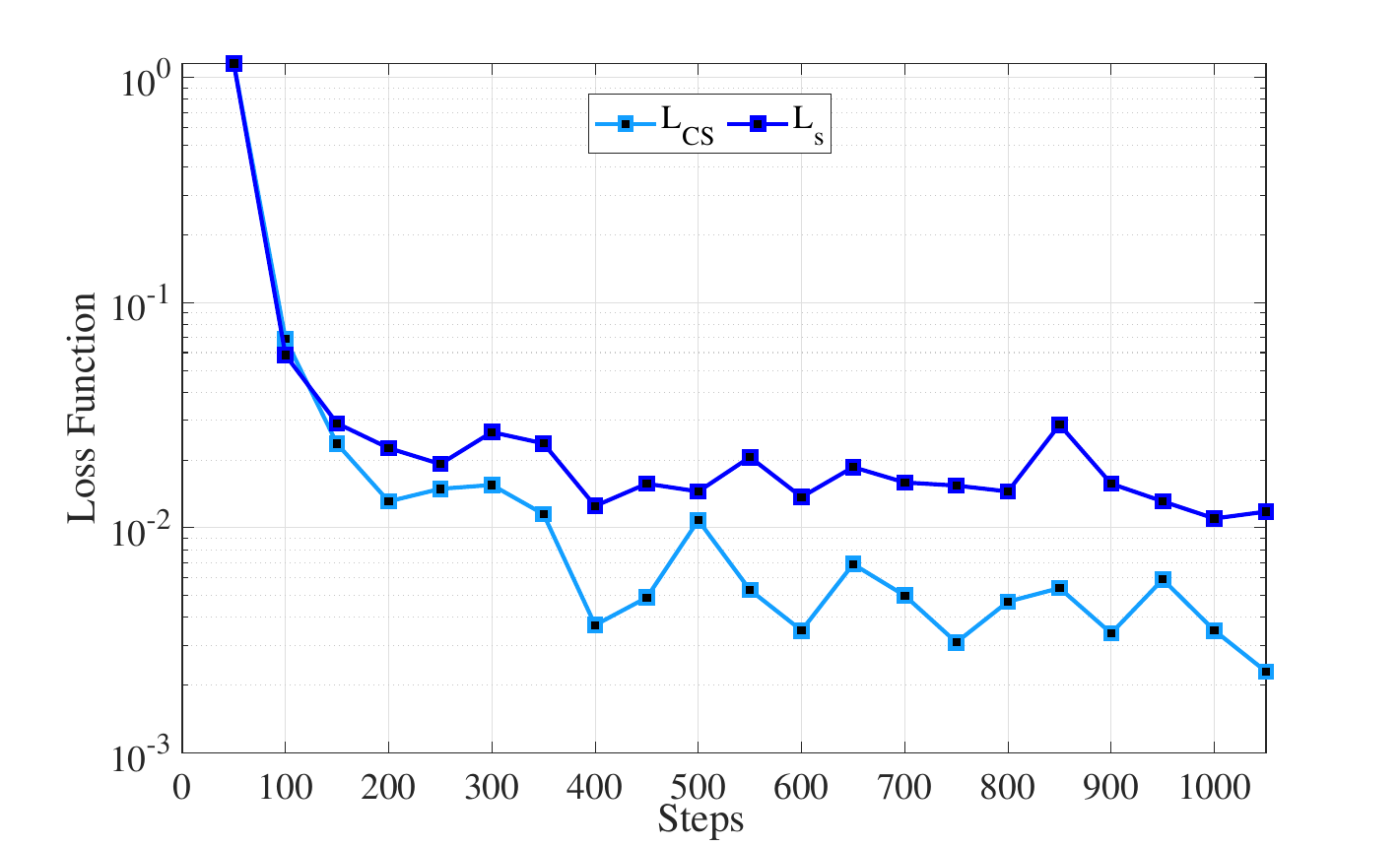}
		\caption{The loss values for $L_{CS}$ and $L_{s}$ servers.}
		\label{fig:joint-disjoint}
	\end{figure}

	\textcolor{black}{In Fig. \ref{fig:joint-disjoint}, we obtain the loss value for CS and SE's. As can be seen, as the steps increase, the loss value for both cases decreases pretty quickly. Since the CS has more data samples and higher computing capacity, the loss function falls more quickly.}
	
	\begin{figure}
		\centering
		\includegraphics[width=1.05\linewidth]{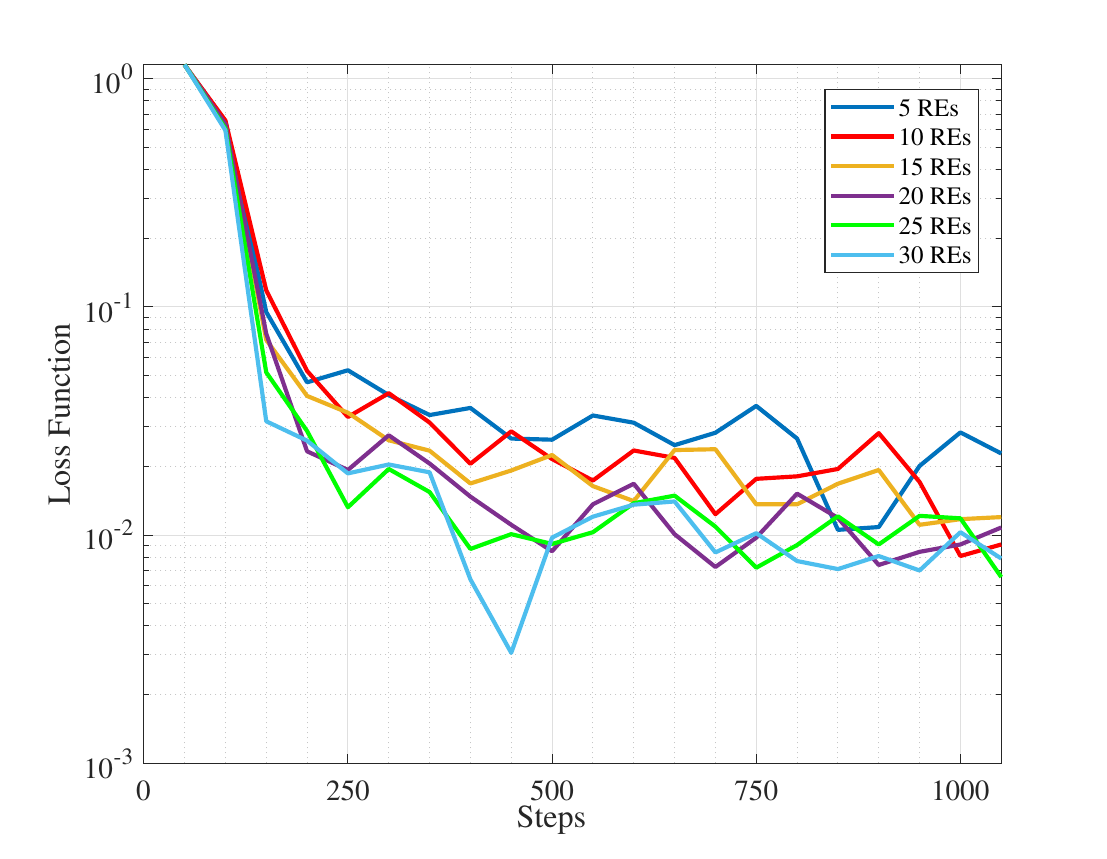}
		\caption{Loss Function for diffrent number of REs.}
		\label{fig:loss-users}
	\end{figure}
	\begin{figure}
		\centering
		\includegraphics[width=1\linewidth]{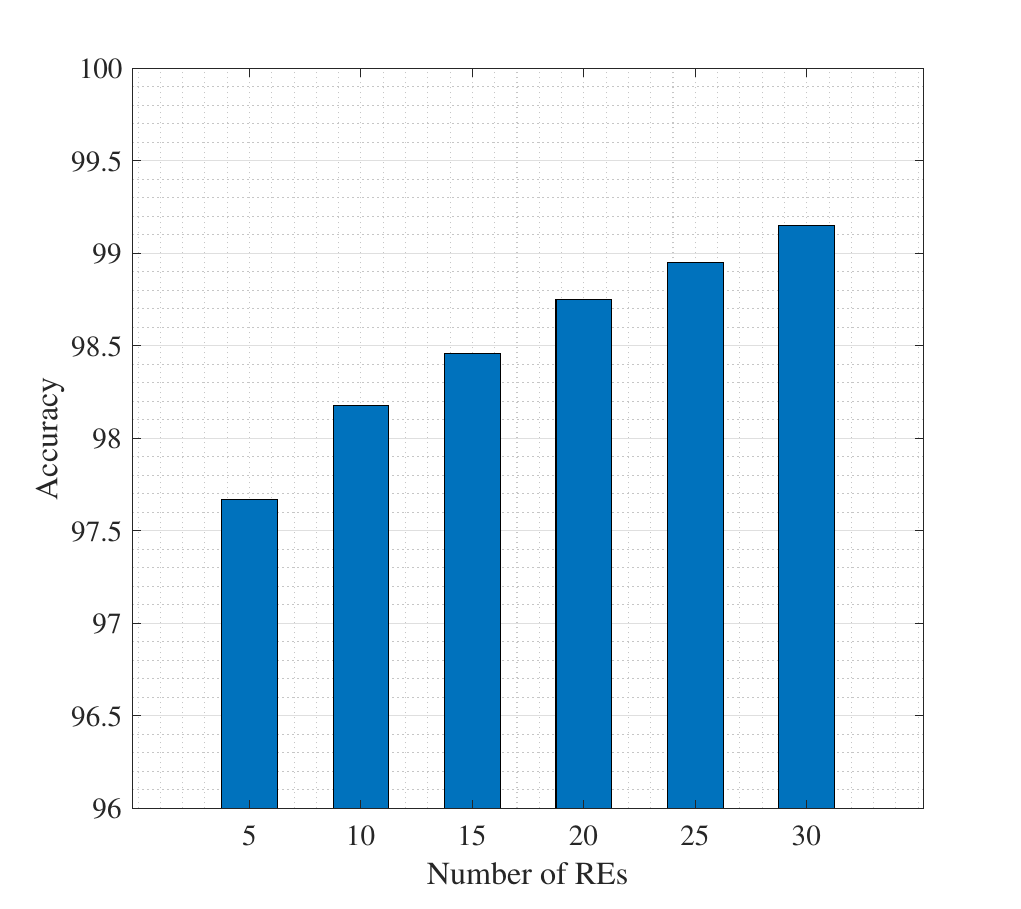}
		\caption{Accuracy of model vs the number of REs.}
		\label{fig:accuracy_user}
	\end{figure}
	In Fig. \ref{fig:loss-users} we observe that by increasing the number of REs, due to  the increase in data volume, the loss decreases. This will contribute in better accuracy as can be seen in Fig. \ref{fig:accuracy_user}. In this figure, we illustrate the effect of the number of RE's on overall accuracy and as can be seen, more RE's will result in an improved accuracy. On the other hand, more RE's mean larger delay. As such, a threshold on the delay will impose an upper bound on the number of RE's and simultaneously on the accuracy. For example, 30 RE's can provide 99\% accuracy.
	On the other hand, this number of RE's causes a delay as large as 0.05 seconds, as can be seen in Fig. \ref{fig:delay-user}, which is within the allowed value by 3GPP  \cite{3gpp_ts22261,5g_hub_urllc}
	
	\subsection{Comparison with the Baseline Scenario}
	\textcolor{black}{
		Now we would like to compare our proposed scheme with a baseline scenario in which the task offloading is performed in a \textit{disjoint} manner, i.e., each RE is restricted to either the CE or a single SE without coordination. Such a rigid allocation increases the reliance on the CE and leads to inefficient utilization of edge resources. In contrast, our proposed \textit{joint} framework allows flexible task distribution across CE and SEs, which not only balances the load but also maximizes edge-side computing.}
	
\begin{figure}
		\centering
		\includegraphics[width=1\linewidth]{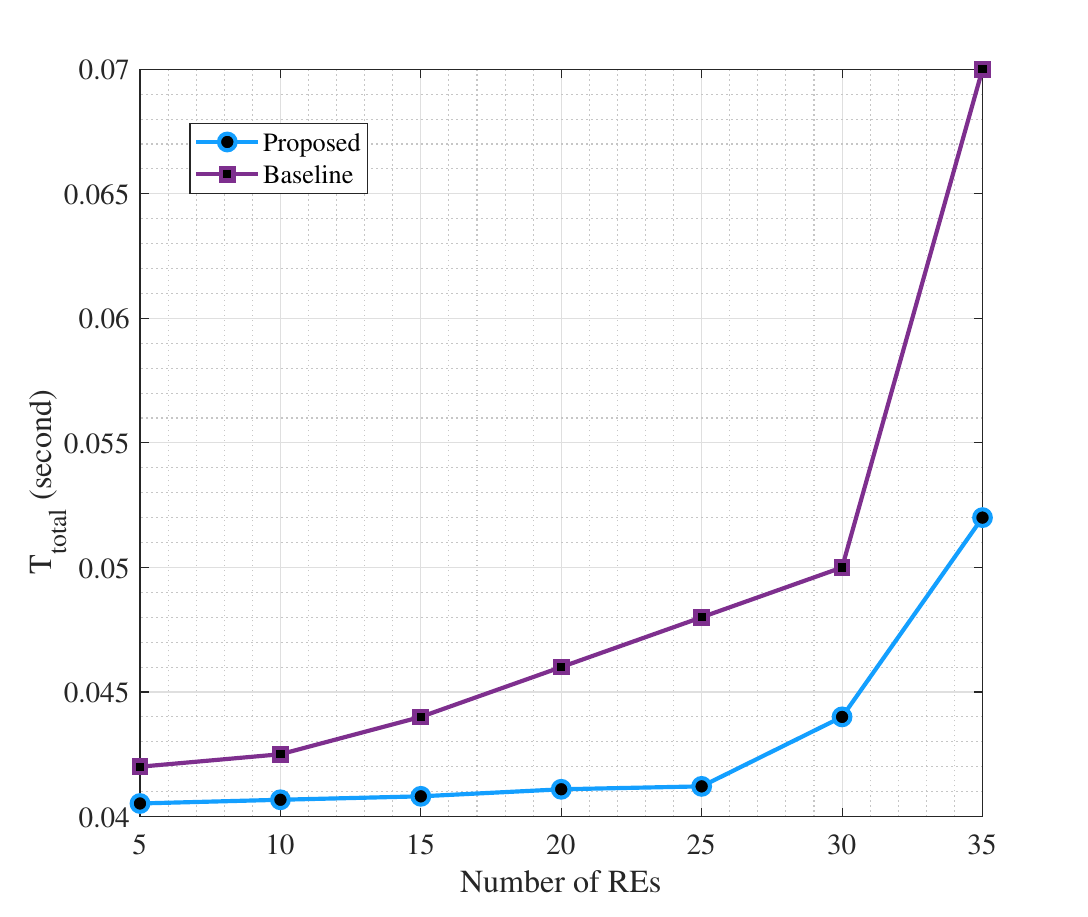}
		\caption{Effect of number of RE's on the total delay in the system.}
		\label{fig:delay-user}
	\end{figure}

\begin{figure}
		\centering
		\includegraphics[width=1\linewidth]{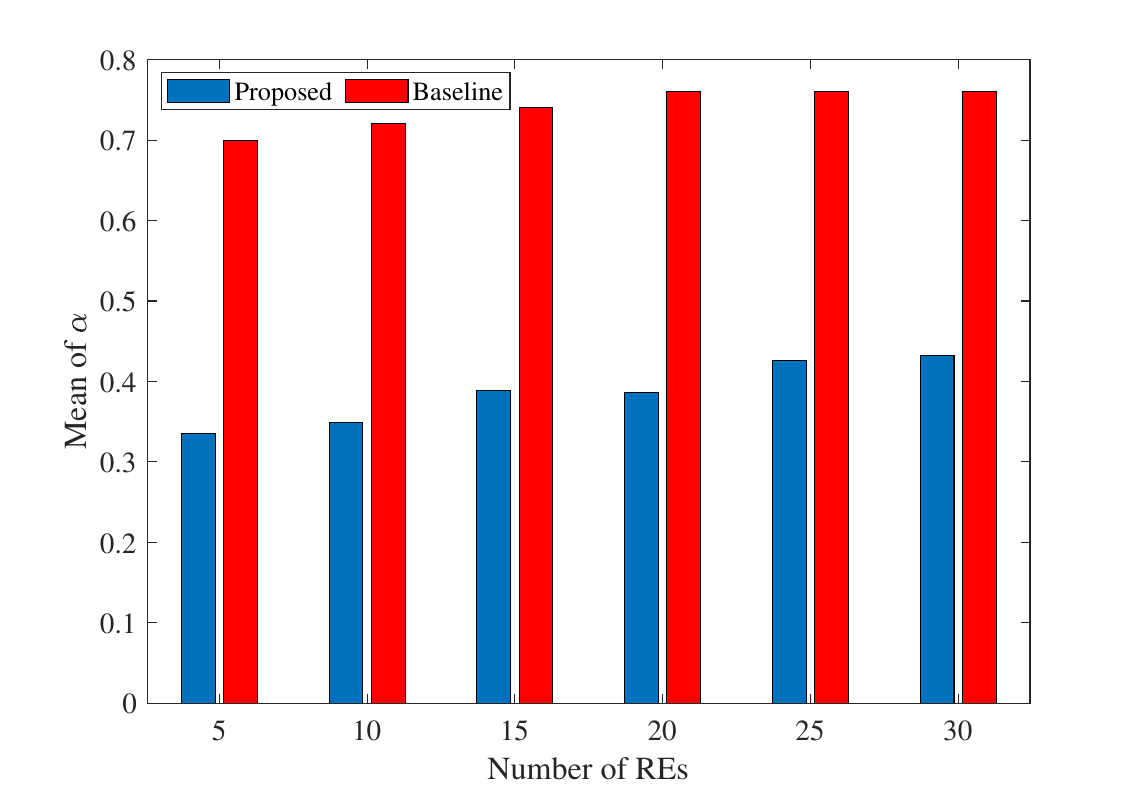}
		\caption{Effect of number of RE's on the mean of $\boldsymbol{\alpha}$.}
		\label{fig:alpha-users}
	\end{figure}

	As can be seen  Fig.\ref{fig:delay-user}, the proposed method causes less delay than the baseline for different values of REs. For example, if the target delay threshold is set to 0.045 seconds, the proposed scheme can accommodate up 30 RE's while the baseline could only afford half of this.
	In Fig.~\ref{fig:alpha-users}, we have compared the proposed method and baseline method in terms of the fraction of tasks that are offloaded on CE. As can be seen, for different values of REs, the load on CE is cut into half when using the proposed framework which is important from practical point of view.

	\subsection{Comparing Non-i.i.d blind and Non-i.i.d. aware Scenarios}
	In this subsection, we first evaluate the performance of the proposed loss model in mitigating the effect of quantity skew, i.e., non-i.i.d aware, as formulated in 
	\eqref{g_rt} and \eqref{quantity_skew}, against the non-i.i.d blind scenario that does not account for it. 
	Quantity skew arises when clients (REs) have highly imbalanced numbers of local samples. 
	Unlike the 
	\textcolor{black}{balanced}
	case, where each client contributes equally, the aggregation here is biased toward clients with larger datasets. 
	
\begin{figure}
		\centering
		\includegraphics[width=1\linewidth]{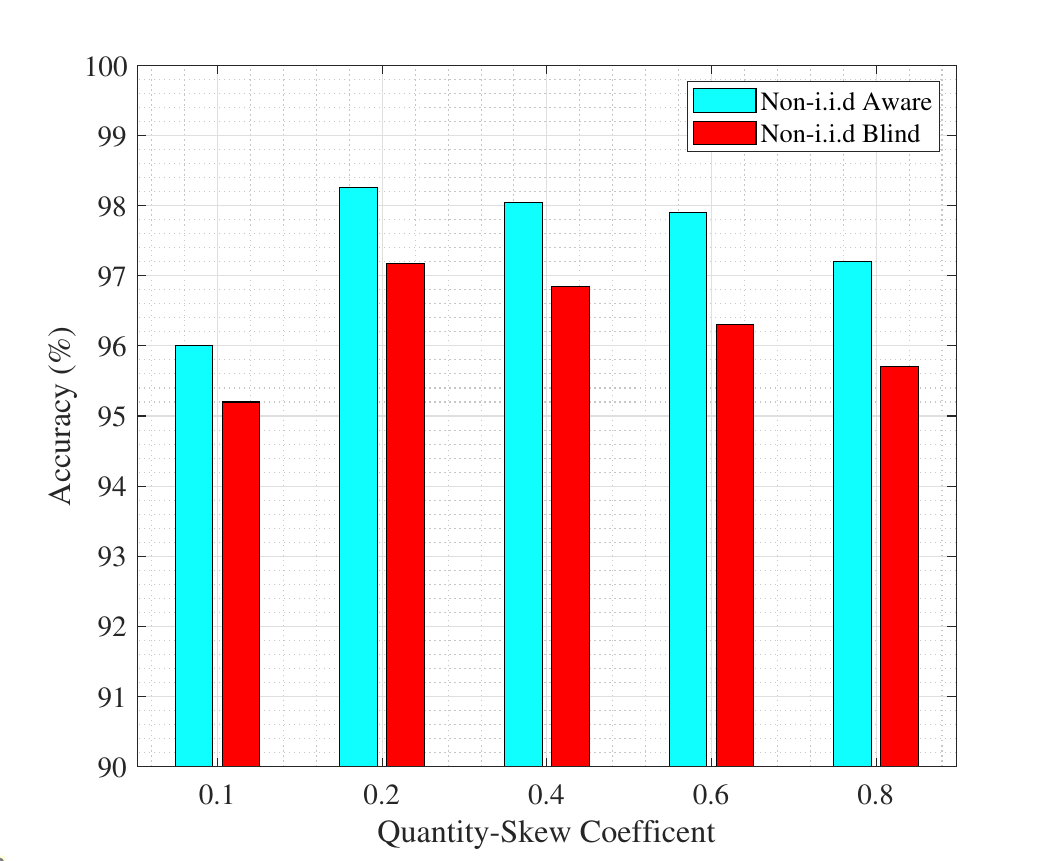}
		\caption{Effect of quantity skew coefficient  $\varrho$ on the total accuracy of model for non i.i.d. blind and aware models.}
		\label{fig:accuracy-quan}
	\end{figure}

	In Fig.~\ref{fig:accuracy-quan}, 
	we evaluate the effect of
	$\varrho$ on accuracy for both non-i.i.d blind and non-i.i.d aware cases.
	As can be seen, for all values of $\varrho$, the proposed scheme improves the accuracy over the baseline scenario. 
	Moreover, for very low values of $\varrho$, corresponding to extremely small sample sizes at the clients, accuracy is less due to insufficient data. As $\varrho$ increases, the number of available samples grows, which enhances performance and leads to higher accuracy up to an optimal point. Beyond this point, however, the variance in the distribution of data across clients becomes significant, introducing instability and larger errors, which ultimately causes accuracy to decrease. Overall, this demonstrates that the proposed scheme effectively mitigates the negative effects of quantity skew and  highlights a non-monotonic relationship between $\varrho$ and accuracy.
	
\begin{figure}
		\centering
		\includegraphics[width=1\linewidth]{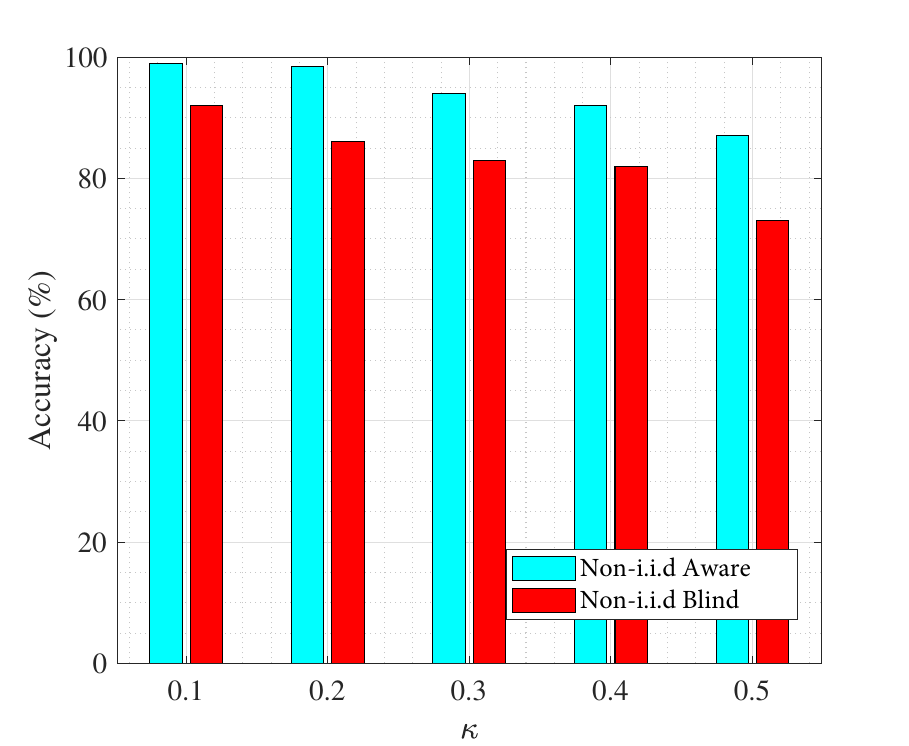}
		\caption{Effect of  correlation on the system accuracy for non i.i.d. blind and aware models.}
		\label{fig:kapp-fov}
	\end{figure}

	Finally, we investigate the impact of the correlation threshold $\kappa$ on overall system accuracy, considering both the coverage overlap and spatial distribution of REs. Our analysis demonstrates that increasing the maximum allowable correlation between mutually visible RE's considerably affects the system's clustering accuracy, as shown in Fig.~\ref{fig:kapp-fov}.
	Specifically, when the correlation threshold $\kappa$ is raised, the system incorporates more highly correlated data from overlapping FoVs, which amplifies the non-i.i.d nature of the collected datasets. This increased correlation leads to model overfitting and reduced generalization capability, ultimately degrading clustering performance. 
	
	As far as non-i.i.d blind and aware scenarios are concerned, we can see that the accuracy of the non-i.i.d aware case has considerably  improved compared to the non-i.i.d blind scenario that does not enforce the FoV constraint derived in ~\eqref{treshold_kappa}.
	The difference, in some cases, is above 10\% which is very significant in clustering and  demonstrates the critical importance of properly regulating angular separation between RE's through mathematical formulation of the correlation threshold. 
	
	Comparing the last 2 Figs, we can see that in contrast to Fig. \ref{fig:kapp-fov}, the improvement in accuracy in Fig. \ref{fig:accuracy-quan} is not significant. However, it is important to note that for many applications, even a slight improvement in accuracy is critical. For example,
	in the context of smart manufacturing, this has the potential to reduce miss-clustering in defect detection. Similarly, in the field of healthcare, marginal gains have been shown to enhance diagnostics reliability \cite{10714214,10297674}. 
	
	\section{Conclusion} \label{conc}

	This work presented a cooperative framework for partial task offloading in Edge-AI systems, leveraging stochastic geometry to model spatial randomness and to guide resource allocation. By jointly optimizing task assignments, offloading ratios, and learning parameters, the proposed solution addresses the dual challenges of latency constraints and non-i.i.d. data distributions. Our correlation-aware formulation integrates spatial dependencies, ensuring that only relevant and timely contributions influence the global model. Through feasibility analysis and a PGD-based optimization method, we demonstrated that the framework not only reduces central server load but also improves accuracy and scalability in heterogeneous MEC environments. Performance evaluations further validated the superiority of our approach compared to baseline models, particularly in mitigating non-i.i.d. effects and ensuring delay guarantees.
	\section*{Appendix I}\label{App1}
	We assume that the class distribution for each RE $r$ at time $t$ satisfies the normalization condition:
	{\small
		\begin{align}
			\label{kolomogorov}
			\sum_k \hat{\mathcal{P}}^{(t)}_{r,k} = \sum_k {\mathcal{P}}^{(t)}_{r,k} = 1, \quad \forall t, \forall r.
		\end{align}
	}
	Assume that at time slot $t-1$, only $K' < K$ classes have been observed (i.e., ${\mathcal{P}}^{(t-1)}_{r,k} > 0$), while the remaining $K - K'$ classes are unseen. To model the evolution of the class distribution over time while maintaining the normalization constraint, we define the estimated distribution at time $t$ as:
	{\small
		\begin{align}
			\sum_k \hat{\mathcal{P}}^{(t)}_{r,k} 
			= e^{-\kappa_{\text{time}}} \underbrace{\left(\sum_{k=1}^{K'} {\mathcal{P}}^{(t-1)}_{r,k} \right)}_{=1} 
			+ (K - K') \epsilon = 1, \quad \forall t, \forall r,
		\end{align}
	}where $\kappa_{\text{time}}$ is a decay parameter controlling the memory of previous distributions, and $\epsilon$ is obtained by
	$
	\epsilon = \frac{1 - e^{-\kappa_{\text{time}}}}{K - K'}.
	$
	\bibliographystyle{ieeetr}
	\bibliography{bibi}
\end{document}